\documentclass[9pt,twocolumn,twoside]{opticajnl}
\journal{opticajournal} 

\setboolean{shortarticle}{true}

\usepackage{amsmath}
\usepackage{multicol}
\usepackage{cuted}
\usepackage{stfloats}
\usepackage{graphicx}
\usepackage{etoolbox}
\usepackage[normalem]{ulem}

\title{Axicon ray transfer matrices}

\author[1,*]{Lukas Leczek}
\author[1]{Jörg Schmiedmayer}
\author[1]{RuGway Wu}

\affil[1]{Vienna Center for Quantum Science and Technology, Atominstitut, TU Wien, Stadionallee 2, 1020 Vienna, Austria}

\affil[*]{lukas.leczek@tuwien.ac.at}

\begin{abstract}
More accurate ray transfer matrices for axicon lenses are derived, and the improvement is demonstrated by direct comparison to ray tracing results of the previous matrices as well as exact analytical calculations.
\end{abstract}

\setboolean{displaycopyright}{false} 

\begin{document}

\maketitle

\section{Introduction}

The term `axicon' was originally introduced to refer to a broad group of optical components that are all figures of revolution \cite{mcleod_axicon_1954}. Today it commonly refers to the conical, refractive axicon, sometimes also called `conical lens', that consists of one flat surface and one shaped like a cone, and is illuminated along the axis of rotation. 

Both the axicon's near- and far-field properties have been used in many applications like laser drilling \cite{Zeng_characteristic_2006}, alignment of  optical systems and mechanical devices, testing the flatness of large surfaces, detecting small objects by observing scattered light and optical triangulation \cite{jaroszewicz_axicon_2005}. 
In quantum gas experiments, axicons have been utilized to create ring potentials used as repulsive walls of uniform (flat-bottom) optical box potentials. Here, both single axicons \cite{manek_generation_1998,Mukherjee_homogeneous_Fermi_2017} and more complex multi-axicon systems \cite{hueck_homogeneous_2D_2017} were implemented to trap ultracold samples of atomic quantum gases of uniform density, which are becoming increasingly relevant for studying phenomena such as superfluidity, turbulence, and phase transitions \cite{Navon_Smith_Hadzibabic_Optical_box_review_2021}. In biology, setups based on  multiple axicons are used to realize size-tunable annular traps for confining biological samples \cite{Shao_size_tunable_2006,shao_dynamically_2006}.

The design of complex optical setups that include several axicons together with other optical elements usually requires careful modeling of the interplay between all optical components. Ray transfer matrices allow efficient ray tracing  calculations and hence convenient checks for such optical designs. As it is of broad interest to implement more complex setups to fulfill multiple requirements, more accurate ray tracing would be of assistance to the design process.

\subsection{The axicon}
\begin{figure}[h]
\centering
\includegraphics[width = 0.45\textwidth]{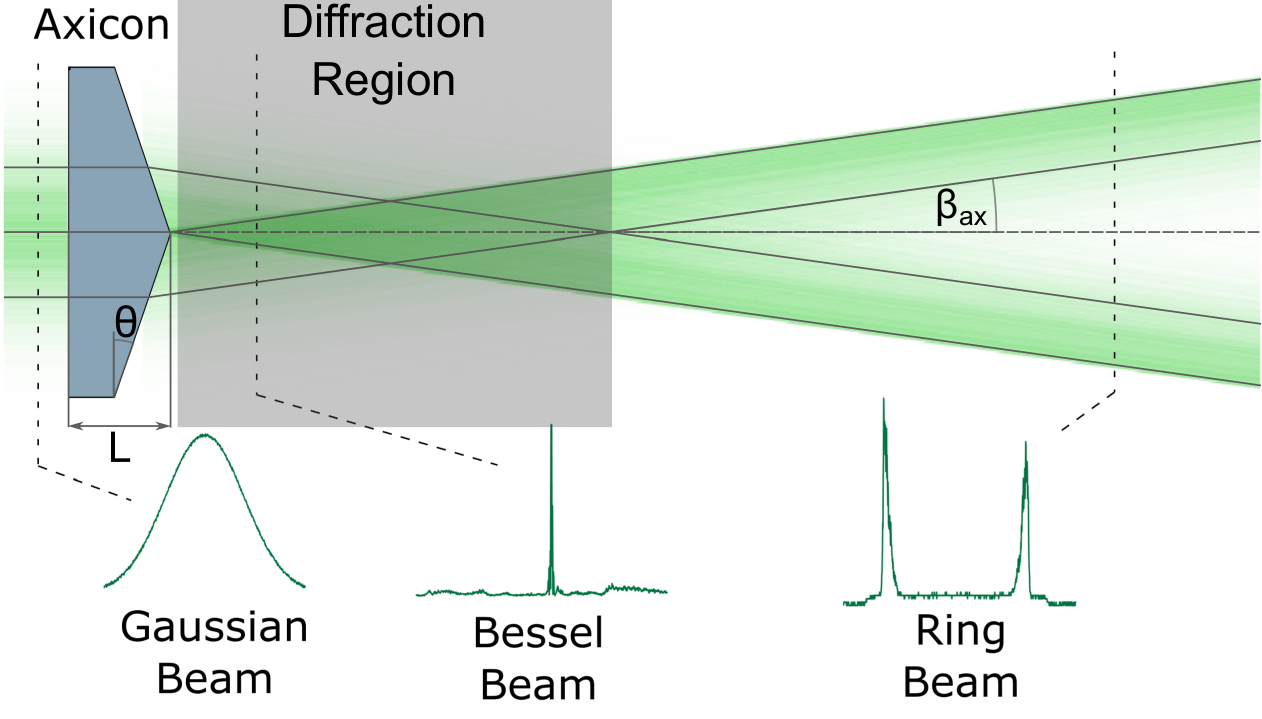}
    \caption{Basic working principle of the axicon: An impinging Gaussian beam is refracted and creates a diffraction region, within which the beam profile is that of a Bessel beam. In the far-field a hollow beam is formed. Here the cross section is a ring with a steep outer edge.}
    \label{Fig:Axicon_plane}
\end{figure}

An axicon (Figure \ref{Fig:Axicon_plane}) is characterized by its thickness $L$, refractive index $n$, and base \mbox{angle $\theta$}, also called its axicon angle. Figure \ref{Fig:Axicon_plane} shows how rays passing through an axicon are refracted and converge. A laser beam with Gaussian intensity distribution impinging on the axicon leads to a Bessel beam being formed in the diffraction region, as well as to a ring-shaped beam profile in the far-field. This ring-shaped beam diverges with an angle given by Snell's law, 
\begin{equation}
\beta_{ax}=\arcsin(n\cdot \sin\theta)-\theta.
\label{eqn:ray_angle}
\end{equation}
The ring pattern has a sharper outer edge than the inner one. Practically, the tip of the axicon is not perfectly sharp, but has a finite bluntness. The intensity profile of the inner edge also shows intensity variations, which can be attributed to imperfections of the optical surface around the axicon's tip \cite{Zeng_characteristic_2006}. For our purpose we focus on the ring-shaped beam in the far-field, since the near-field behavior is governed by interference effects, which cannot be modeled with ray transfer matrices.

\subsection{Ray transfer matrices}

In ray tracing by ray transfer matrices in a 2D plane, a ray is locally described by its distance from the optical axis $y$ and its angle with respect to the axis, written in a vector $(y,\alpha)^T$. Heights are positive above the optical axis, and angles are positive for rays traveling upward, i.e.\ counterclockwise from the direction of propagation. Free space propagation, an optical interface, or an optical component are commonly represented by $2\times2$ matrices and the effect on a ray can be obtained by multiplying the ray vector with the matrix:

\begin{equation}
\begin{pmatrix}
 y_2\\
 \beta  \\
\end{pmatrix}=\begin{pmatrix}
 A & B \\
 C & D  \\
\end{pmatrix}\cdot
\begin{pmatrix}
 y_1\\
 \alpha  \\
\end{pmatrix},
\label{eq:matrix_abcd}
\end{equation}
where $y_2$ is the new height and $\beta$ the new angle of the ray after the component.

\begin{figure}[h!]
    \centering
    \includegraphics[width = 8.5cm]{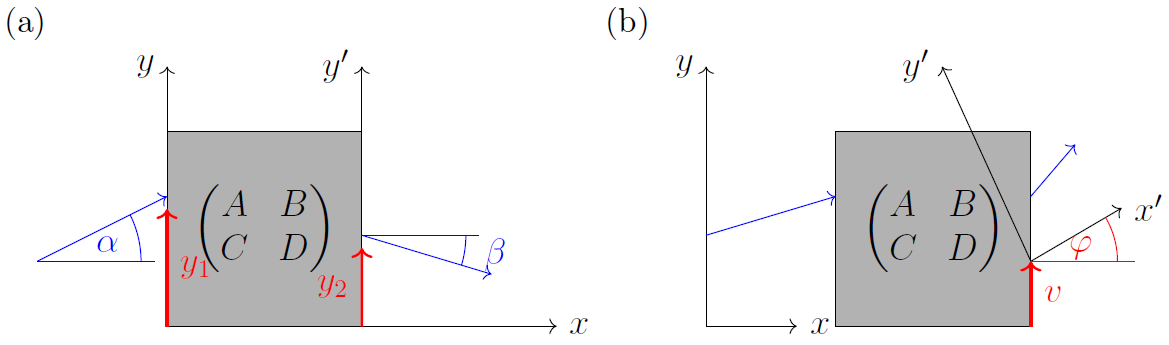}
    \caption{Schematic comparison of (a) a $2\times2$ ray transfer matrix and (b) a $3\times3$ ray transfer matrix. The $3\times3$ matrix introduces additional tilt and decentering compared to the $2\times2$ case.}
    \label{fig:ABCDEF}
\end{figure}

Axicons additionally decenter ($v$) and tilt ($\varphi$) rays independently of $y$ and $\alpha$ \cite{gross_handbook_2005}, see Figure \ref{fig:ABCDEF}(b). This cannot be captured by $2\times2$ matrices, making it necessary to introduce $3\times3$ matrices. The vectors are extended by an additional element, which is set to 1.

The emerging ray is obtained as
\begin{equation}
\begin{pmatrix}
 y_2\\
 \beta  \\
 1\\
\end{pmatrix}=\begin{pmatrix}
 A & B & v \\
 C & D & \varphi \\
 0 & 0 & 1\\
\end{pmatrix}\cdot
\begin{pmatrix}
 y_1\\
 \alpha  \\
 1\\
\end{pmatrix}.
\label{eq:matrix_abcdef}
\end{equation}
A ray transfer matrix for axicons was first given by Zhao \cite{zhao_ray_1999}.
\begin{equation}
M_{ax}^0=
\begin{pmatrix}
1- \tan\theta \cdot \tan\beta_{ax} & 0 & \pm L\cdot \tan\beta_{ax} \\
0&1&\mp \beta_{ax}\\
0&0&1\\
\end{pmatrix},
\label{eq:axiconmatrix}
\end{equation}
where $L$ is the thickness of the axicon, $\theta$ the base angle of the axicon and $\beta_{ax}$ the bending angle calculated with equation \ref{eqn:ray_angle}. The upper signs refer to the upper half-plane of the axicon. The matrix was derived with the flat face as reference plane and with the deflection angle for light entering through the flat side, i.e. for forward-facing orientation. It does not describe the reverse-facing axicon.
The result implicitly assumes an approximation similar to the thin lens approximation for spherical lenses: that a ray enters and exits the axicon at the same height, and that the axicon bends each ray by the same angle $\beta=\alpha\mp\beta_{ax}$ regardless of the impinging angle $\alpha$. These approximations apply for small angles $\alpha$. As shown in Section \ref{Section:derivation}, this matrix keeps only the $\alpha$-independent terms
of the exact solution and passes the incident angle through unchanged. Its error therefore grows linearly with $\alpha$ and we refer to
it as the zeroth-order matrix.

\section{Improved ray-transfer matrices}

To obtain more accurate matrices for axicons we analytically trace the rays and obtain a more complete linear approximation that can be written in matrix form. We carry out this procedure for both the forward-facing axicon (cone pointing in the direction of light propagation, denoted $\rightarrow$) and the reverse-facing axicon (cone pointing against the direction of light propagation, denoted $\leftarrow$). For both orientations, the input and output ray coordinates are referenced to the flat face of the axicon. The improved matrices obtained are given in equations \ref{eq:axicon_matrix_new_fw} and \ref{eq:axicon_matrix_new_rev}.
\begin{strip}
\hrule
\vspace{0.25cm}
Ray transfer matrix for the forward facing axicon:
\begin{equation}
    M_{ax}^{\rightarrow}=
    \left(
    \begin{array}{ccc}
    1-\tan\beta^{\rightarrow}_{ax}\tan\theta & -L \left( \tilde{n}^{\rightarrow}_{ax}\left(1+\tan^2\beta^{\rightarrow}_{ax}\right)-\frac{1-\tan\beta^{\rightarrow}_{ax}\tan\theta}{n} \right)  & \pm L\tan\beta^{\rightarrow}_{ax} \\ 
    0 & \tilde{n}^{\rightarrow}_{ax} & \mp\beta^{\rightarrow}_{ax} \\
    0 & 0 & 1 \\ 
\end{array}
\right)
\label{eq:axicon_matrix_new_fw}
\end{equation}

Ray transfer matrix for the reverse facing axicon:
\begin{equation}
M_{ax}^{\leftarrow}=\left(
\begin{array}{ccc} 
1+\tan \tilde{\beta}^{\leftarrow}_{ax} \tan\theta & L(1+\tan^2 \tilde{\beta}^{\leftarrow}_{ax})\frac{\tilde{n}^{\leftarrow}_{ax}}{n}-L(1+\tan \tilde{\beta}^{\leftarrow}_{ax} \tan\theta) & \mp L\tan\tilde{\beta}^{\leftarrow}_{ax} \\
0 & \tilde{n}^{\leftarrow}_{ax}\frac{\cos\tilde{\beta}^{\leftarrow}_{ax}}{\sqrt{1-n^2\sin^2\tilde{\beta}^{\leftarrow}_{ax}}} & \mp\beta^{\leftarrow}_{ax} \\
0 & 0 & 1 \\
\end{array}
\right)
\label{eq:axicon_matrix_new_rev}
\end{equation}
\hrule
\end{strip}
\noindent
To express the matrices compactly, we introduce the auxiliary variables:
{\small
\begin{gather*}
    \begin{aligned}
        \beta^{\rightarrow}_{ax} &= \arcsin\left( n\,\sin\theta \right) - \theta  &
        \tilde{n}^{\rightarrow}_{ax} &= \frac{\cos\theta}{\sqrt{1 - n^2\sin^2(\theta)}}   \\
    \tilde{\beta}^{\leftarrow}_{ax} &= \theta-\arcsin\left(\frac{\sin\theta}{n}\right)  &
    \tilde{n}^{\leftarrow}_{ax} &= \frac{\cos\theta}{\sqrt{1-\frac{\sin^2\theta}{n^2}}}
    \end{aligned} \\
    \beta^{\leftarrow}_{ax}=\arcsin\left(n\sin\left(\theta-\arcsin\left(\frac{\sin\theta}{n}\right)\right)\right)=\arcsin\left(n\sin\tilde{\beta}^{\leftarrow}_{ax}\right)
\end{gather*}
}

\begin{figure}[h!]
    \centering
    \includegraphics[width=3.16in]{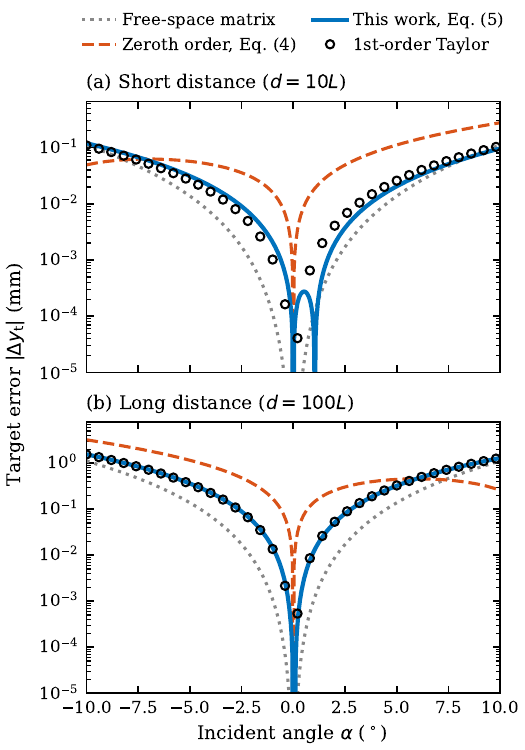}
    \caption{Comparison of absolute target error for a typical axicon ($\rightarrow$, $L=6.2$ mm, $\theta = 10^\circ$, $n=1.45$) as a function of incident angle, evaluated for a light ray at a distance $y_1=1$ mm from the optical axis. Red dashed curves show the performance of the zeroth-order axicon matrix, the blue solid line shows the performance of the matrix proposed in this work and black circles the first-order Taylor approximation of the analytic solution. For $|\alpha| \lesssim 6^\circ$, where the common second-order error is small, the proposed matrix has a smaller error than the zeroth-order matrix at both distances, by a factor of 5 to 20 at $|\alpha| = 2^\circ$. The error made by the standard free space propagation ray matrix is plotted with gray dotted curves to show the typical magnitude of errors in ray transfer matrices.}
    \label{fig:error_comparison}
\end{figure}

Comparing the forward matrix, equation \ref{eq:axicon_matrix_new_fw} to the zeroth-order matrix, they differ only in the second column. For reverse orientation, equation \ref{eq:axicon_matrix_new_rev}, also the $\alpha$-independent terms differ, which points to the fact that equation \ref{eq:axiconmatrix} is not accurate for a reverse-facing axicon even at normal incidence. We provide the derivations of the improved ray transfer matrices in section \ref{Section:derivation}, which is based on the derivation first given in the thesis of one of the authors~\cite{Leczek2024}.
To isolate the error of the axicon matrices from the paraxial error of free-space propagation, we apply each matrix only to the axicon and propagate the resulting ray exactly to a target at distance $d$, $y_t = y_2 + d\tan\beta$ instead of $y_2 + d\beta$, and compare with the exact analytical ray tracing result.
Figure \ref{fig:error_comparison} shows these absolute target errors for a ray at $y_1 = 1$~mm and target distances $d = 10L$ (a) and $d = 100L$ (b), for the zeroth-order matrix (red dashes), the matrix proposed in this work (solid blue line) and the first-order Taylor approximation of the analytical solution (black circles). The dotted curves show the paraxial error of the free-space matrix over the same distance as a visual benchmark. The proposed matrix is more accurate, by a factor of 5 to 20 at $|\alpha| = 2^\circ$, as long as the second-order error, which no linear matrix can capture, remains small compared to the first-order error of the zeroth-order matrix. At larger angles the second-order error dominates both matrices and it can partly cancel the first-order error of $M_{ax}^0$, which causes the crossings at $\alpha \approx -7^\circ$ in (a) and $\alpha \approx +6^\circ$ in (b). At $d = 100L$ the proposed matrix coincides with the first-order Taylor expansion, because there the error is dominated by the exit angle, whose first-order term the matrix reproduces exactly.

\section{Conclusion}

We closely examined the axicon lens, derived improved ray transfer matrices for axicons in both forward and reverse orientations, and characterized their performance. Our results can be used for efficient and accurate modeling of optical setups, relevant for various applications involving axicons.

\section{Derivation of axicon ray transfer matrices} \label{Section:derivation}

\begin{figure}[h]
    \centering
    \includegraphics[width = 7cm]{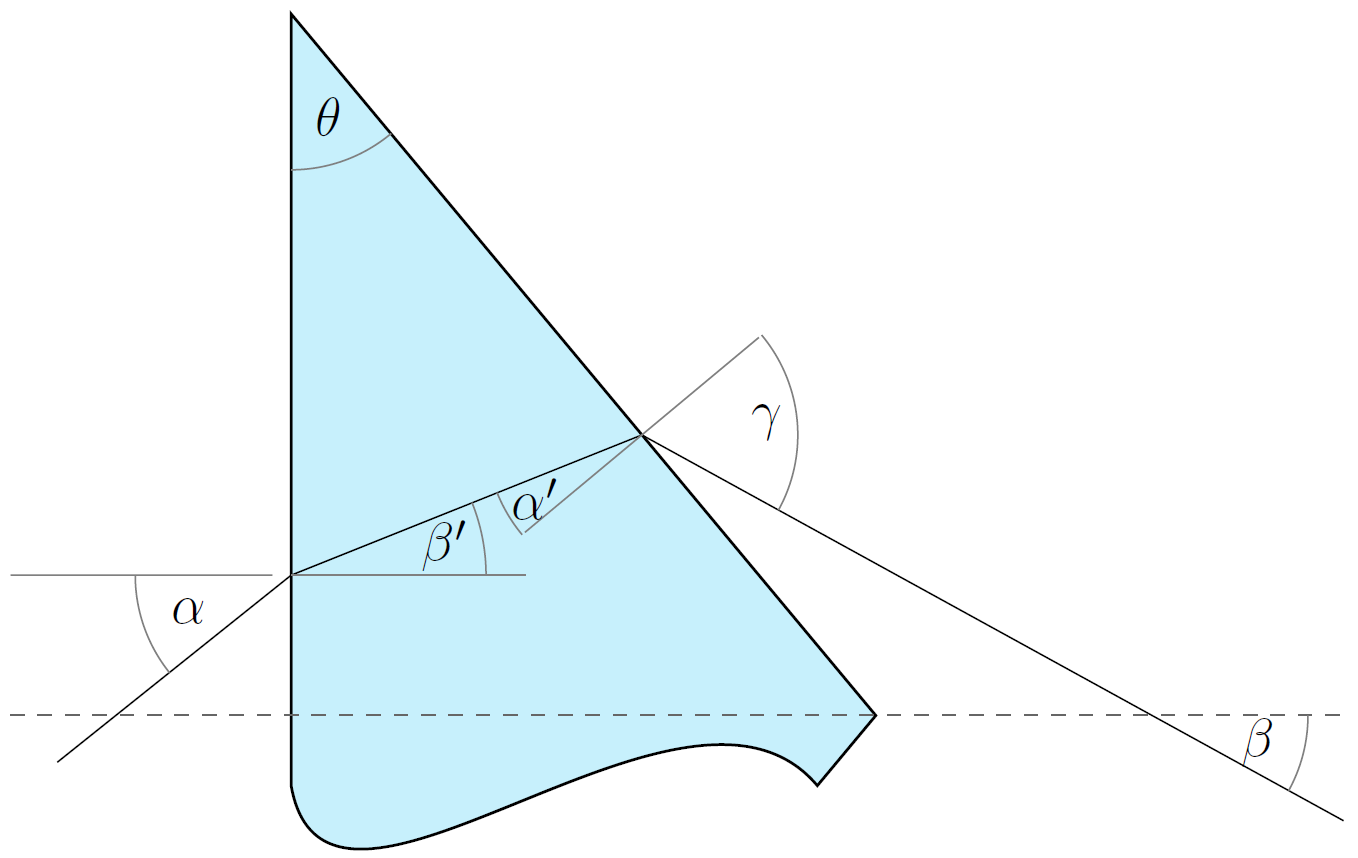}
    \caption{Angles for a ray traveling through the upper half-plane of an axicon.}
    \label{fig:ax_angles}
\end{figure}

Figure \ref{fig:ax_angles} shows a ray passing through a forward-facing ($\rightarrow$) axicon with base angle $\theta$ and refractive index $n$. The angle of the incoming ray $\alpha$ can take values between $-\frac{\pi}{2}$ and $+\frac{\pi}{2}$. The incoming ray hits the flat side of the axicon at height $y_1$, and after passing the axicon the outgoing ray emerges with angle $\beta$ and has height $y_2$, obtained by extrapolating it back to the flat face.

Applying Snell's law at both surfaces of the axicon, we obtain
\begin{eqnarray}
\sin\alpha&=&n\cdot \sin\beta' \implies \beta'=\arcsin\left(\frac{\sin\alpha}{n}\right)\label{eq:snell1}\\
\sin\gamma&=&n\cdot \sin\alpha' \label{eq:snell2}
\end{eqnarray}
Using the angle relations
\begin{eqnarray}
\alpha'=\theta-\beta' \quad, \quad
\beta=\theta -\gamma \quad, \label{eq:winkel2}
\end{eqnarray}
we obtain
\begin{eqnarray}
\sin\gamma&=& n\cdot \sin(\theta-\beta') = n\cdot\left(\sin\theta\cdot\cos\beta'-\sin\beta'\cdot \cos\theta\right) \nonumber \\[10pt]
&=& n\cdot\sin\theta\cdot\cos\left(\arcsin\left(\frac{\sin \alpha}{n}\right)\right)-\sin \alpha\cdot \cos\theta \quad. \nonumber
\label{eqn:sin_gamma}
\end{eqnarray}
Using $\cos(\arcsin x)=\sqrt{1-x^2}$, which is non-negative since $\arcsin$ takes values in $[-\pi/2,\pi/2]$, we obtain:
\begin{equation}
\gamma=\arcsin\left[n\cdot \sin\theta \cdot\sqrt{1-\frac{\sin^2\alpha}{n^2}}-\sin\alpha\cdot \cos\theta\right] \nonumber
\end{equation}
Using equation \ref{eq:winkel2} then leads to the general result for the angle $\beta$ after the axicon:
\begin{equation}
		\beta(\alpha)=\arcsin\left[\mp n\cdot \sin\theta \cdot\sqrt{1-\frac{\sin^2\alpha}{n^2}}+\sin\alpha\cdot \cos\theta\right]\pm\theta
        \label{eq:beta_exact}
\end{equation}
The upper half-plane is denoted by the upper sign in the formula. A similar derivation  gives the result for the lower half-plane denoted by the lower signs. Inserting $\alpha=0$ gives the same result as equation \ref{eqn:ray_angle}.

\subsection*{Axicon in forward orientation: $\rightarrow$}
First we consider the forward-facing axicon, whose flat surface is oriented towards the incoming light, and show the derivation for the upper half-plane. The result for the lower half-plane can be obtained following the same procedure, or by replacing the axicon angle $\theta$ with $-\theta$ in the solution for the upper half-plane. The flat surface of the axicon is chosen as a reference plane.

The angle after the axicon $\beta$ is given analytically by equation \ref{eq:beta_exact}. Since the transfer matrix can only hold terms linear in $\alpha$ and $y_1$, equation \ref{eq:beta_exact} is Taylor-expanded and only the linear terms are considered. It is assumed that $|\alpha|$ is small and thus the expansion is centered around $\alpha=0$:
\begin{eqnarray}
\beta(\alpha)&=&\beta (0)+\frac{\partial \beta}{\partial \alpha} \bigg\rvert_{\alpha=0}\alpha+\mathcal{O}(\alpha^2) \nonumber \\
&=& \theta -\arcsin\left(n\,\sin\theta\right)+\frac{\alpha \,\cos\theta}{\sqrt{1-n^2\,\sin^2\theta}} +\mathcal{O}(\alpha^2) \nonumber \\
      &=&-\beta^{\rightarrow}_{ax}+\alpha\frac{\cos\theta}{\sqrt{1-n^2\,\sin^2\theta}}+\mathcal{O}(\alpha^2) \nonumber
\end{eqnarray}

The analytical solution for the ray height $y_2$ can be derived as: 
{\small
\begin{eqnarray}
y_2=y_1+\frac{L-y_1\tan\theta}{1+\tan\theta\,\tan\left(\arcsin\left(\frac{\sin\alpha}{n}\right)\right)}\left(\tan\left(\arcsin\left(\frac{\sin\alpha}{n}\right)\right)-\tan\beta\right) \nonumber
\end{eqnarray}
}
A similar expansion can be done here:

\begin{eqnarray}
y_2&=&y_2^{(0)}+\alpha y_2^{(1)}+\mathcal{O}(\alpha^2) \nonumber \\[10pt]
y_2^{(0)}&=&y_1-\tan\left(\theta -\arcsin\left( n\,\sin\theta \right)\right)\,\left(L-y_1\,\tan\theta\right) \nonumber \\
&=& y_1+\tan\beta^{\rightarrow}_{ax}(L-y_1\tan\theta) \nonumber \\
&=&y_1(1-\tan\beta^{\rightarrow}_{ax}\tan\theta)+L\tan\beta^{\rightarrow}_{ax} \nonumber \\    
y_2^{(1)}&=&-\left( L-y_1\,\tan\theta \right)\bigg(\frac{\cos\theta}{\sqrt{1-n^2\,\sin^2 \theta }}-\frac{1}{n} \nonumber \\
& &+\frac{\tan^2\left(\theta -\arcsin\left(n\,\sin\theta\right)\right)\,\cos\theta}{\sqrt{1-n^2\,\sin^2\theta}} \nonumber \\
& & -\frac{\tan\left(\theta -\arcsin\left(n\,\sin\theta\right)\right)\,\tan\theta}{n}\bigg) \nonumber
\end{eqnarray}
Since the matrix cannot account for mixed terms like $\alpha\cdot y_1$, those are left out, which gives the first-order term for the ray height:
{\small
\begin{eqnarray}
y_2^{(1*)}&=&-L \left( \frac{\cos\theta\left(1+\tan^2\beta^{\rightarrow}_{ax}\right)}{\sqrt{1-n^2\,\sin^2\theta}}-\frac{1-\tan\beta^{\rightarrow}_{ax}\tan\theta}{n}  \right) .\nonumber
\end{eqnarray}
}
The same derivation can be done for the lower half-plane. Finally the first-order approximation for angle $\beta$ as well as the terms $y_2^{(0)}$ and  $y_2^{(1*)}$ are obtained, which, when written in matrix form, gives the first-order ray transfer matrix for the forward-facing axicon, shown in equation \ref{eq:axicon_matrix_new_fw}. Comparing $y_2^{(0)}$ to the zeroth-order matrix in equation \ref{eq:axiconmatrix} shows that they are indeed identical.

\subsection*{Axicon in reverse orientation: $\leftarrow$}
The ray transfer matrix for an axicon facing in the opposite direction has, to our knowledge, not been published outside the thesis of one of the authors~\cite{Leczek2024}. It is derived following the same steps as for the matrix for the forward-facing axicon. The angle after the axicon $\beta$ can be written as:  
{\small
\begin{eqnarray}
    \beta(\alpha)&=&-\arcsin\left(n\,\sin\left(\theta -\arcsin\left(\frac{\sin\left(\alpha +\theta \right)}{n}\right)\right)\right). \nonumber
\end{eqnarray}
}
This expression can again be Taylor-expanded which leads to:
\begin{eqnarray}
 \beta&\approx& \alpha\frac{\cos\tilde{\beta}^{\leftarrow}_{ax}}{\sqrt{1-n^2\sin^2\tilde{\beta}^{\leftarrow}_{ax}}}\frac{\cos\theta}{\sqrt{1-\frac{\sin^2\theta}{n^2}}}-\beta^{\leftarrow}_{ax}. \nonumber
\end{eqnarray}
The analytical expression for the ray height $y_2$ can be derived as: 
{\small
\begin{eqnarray}
    y_2=y_1-\left(L-\frac{y_1-L\tan\alpha}{\cot(\theta)-\tan\alpha}\right)\left(\tan\alpha+\tan\left(\theta-\arcsin\left(\frac{\sin(\alpha+\theta)}{n}\right)\right)\right) \nonumber
\end{eqnarray}
}
This again can be Taylor expanded and leads to:
{\small
\begin{eqnarray}
    y_2^{(0)}&=&y_1-\tan\left(\theta -\arcsin\left(\frac{\sin\theta}{n}\right)\right)\,\left(L+\frac{y_1}{\tan\left(\theta -\frac{\pi }{2}\right)}\right) \nonumber\\
    &=&y_1(1+\tan\tilde{\beta}^{\leftarrow}_{ax}\tan\theta)-L\tan\tilde{\beta}^{\leftarrow}_{ax} \quad. \nonumber
\end{eqnarray}
\begin{eqnarray}
    y_2^{(1*)}&=&L\,\left(\frac{\cos\theta}{n\,\sqrt{1-\frac{\sin^2\theta}{n^2}}}+\frac{\tan^2\left(\theta -\arcsin\left(\frac{\sin\theta}{n}\right)\right)\,\cos\theta}{n\,\sqrt{1-\frac{\sin^2\theta}{n^2}}}\right)\nonumber \nonumber \\
    & &-L+\frac{L\,\tan\left(\theta -\arcsin\left(\frac{\sin\theta}{n}\right)\right)}{\tan\left(\theta -\frac{\pi }{2}\right)} \nonumber \\
    &=& -L \left(1+\tan\tilde{\beta}^{\leftarrow}_{ax}\tan\theta \right)+L (1+\tan^2\tilde{\beta}^{\leftarrow}_{ax})  \frac{\cos \theta}{n \sqrt{1-\frac{\sin^2\theta}{n^2}}}  \quad.\nonumber
\end{eqnarray}
}
Calculations for the lower half-plane show a similar result with some changed signs. Together with the result for the upper half-plane, they give the ray transfer matrix for the reverse-facing axicon (equation \ref{eq:axicon_matrix_new_rev}).

\begin{backmatter}
\bmsection{Funding} This research was supported by the Austrian Science Fund (FWF) stand-alone project NEqD-si1D, and Austrian Academy of Sciences ESQ Discovery grant FFLO1DF.
\bmsection{Acknowledgment} During final manuscript preparation, the authors used Claude (Anthropic, Opus 5.5) for language editing and for checking the algebraic steps of the derivations. All equations, results, figures and conclusions were derived and verified by the authors, who reviewed all output of the tool and take full responsibility for the content of this Letter.
\bmsection{Disclosures}
The authors declare no conflicts of interest.
\bmsection{Data availability} Data underlying the results presented in this paper may be obtained from the authors upon reasonable request.

\end{backmatter}

\bibliography{Bibliography}

\end{document}